\documentclass[10pt,twocolumn,letterpaper]{article}

\usepackage[T1]{fontenc}
\usepackage{times}
\usepackage[hmargin=.8125in,vmargin=1in,columnsep=.3125in]{geometry}

\usepackage{amsmath,amssymb,graphicx,booktabs,multirow,xcolor}
\usepackage[font=small,labelsep=period,skip=6pt]{caption}
\usepackage{enumitem,titlesec}
\usepackage[numbers,sort&compress]{natbib}
\usepackage[hyphens]{url}
\definecolor{linkblue}{rgb}{0.21,0.49,0.74}
\usepackage[breaklinks,colorlinks,allcolors=linkblue]{hyperref}
\usepackage[capitalize]{cleveref}
\crefname{table}{Tab.}{Tabs.}
\Crefname{table}{Table}{Tables}

\newif\ifshowrevisions
\showrevisionsfalse
\DeclareRobustCommand{\khrho}[1]{\ifshowrevisions\textcolor{green!50!black}{#1}\else#1\fi}

\renewenvironment{abstract}{\section*{\makebox[\linewidth]{\abstractname}}}{\par}

\setlist[itemize]{noitemsep,leftmargin=*,topsep=0pt}
\titleformat{\section}{\large\bfseries}{\thesection.}{.45em}{}
\titleformat{\subsection}{\normalsize\bfseries}{\thesubsection.}{.45em}{}
\titleformat{\subsubsection}{\normalsize\bfseries}{\thesubsubsection.}{.45em}{}
\titlespacing*{\section}{0pt}{10pt plus 2pt minus 2pt}{7pt}
\titlespacing*{\subsection}{0pt}{8pt plus 2pt minus 2pt}{5pt}
\titlespacing*{\subsubsection}{0pt}{6pt plus 2pt minus 2pt}{3pt}

\makeatletter
\newcommand{\para}{\@startsection{paragraph}{4}{\z@}%
  {0.5ex \@plus 0.3ex \@minus 0.2ex}%
  {-0.6em}%
  {\normalfont\normalsize\bfseries}}
\makeatother

\hypersetup{
  pdftitle={ECO: Evidence-Centric Optimization for Robust Reasoning under Joint Audio-Visual Corruption},
  pdfauthor={Kyeongha Rho, Tae Wook Haam, Jongmin Choi, Kangwook Jang, Joon Son Chung}
}

\title{\bfseries ECO: Evidence-Centric Optimization for Robust Reasoning\\
  under Joint Audio-Visual Corruption}
\author{%
  \khrho{Kyeongha Rho}\textsuperscript{1,}\thanks{\khrho{Equal contribution.}}\quad
  \khrho{Tae Wook Haam}\textsuperscript{1,}\footnotemark[1]\quad
  \khrho{Jongmin Choi}\textsuperscript{1}\quad
  \khrho{Kangwook Jang}\textsuperscript{1}\quad
  \khrho{Joon Son Chung}\textsuperscript{1}\\[.4em]
  \normalsize\textsuperscript{1}\khrho{Korea Advanced Institute of Science \& Technology (KAIST)}}
\date{}

\begin{document}
\maketitle
\begin{abstract}

Audio-visual large language models remain vulnerable when audio and video are jointly corrupted.
We find that these failures lie less in the model's reasoning than in the evidence it states.
The model overlooks or distorts cues that remain observable and then reasons coherently from these flawed premises, and chain-of-thought (CoT) prompting even lowers its accuracy.
We propose \textbf{Evidence-Centric Optimization (ECO)}, a two-stage training framework that targets this evidence for robust reasoning under joint input corruption.
First, Corroborated CoT builds supervised fine-tuning targets from claims about the corrupted input that the paired clean input corroborates, excluding clean-only premises and reducing corruption-induced errors.
Second, evidence-centric reinforcement learning branches rollouts at the evidence--reasoning boundary, credits each evidence description by the success rate of its reasoning continuations, and compares each continuation only with those sharing its evidence.
An auxiliary evidence-gain term further credits evidence by how much it raises the probability of the correct answer, providing an evidence signal even when sampled outcomes tie.
With all evaluation corruption types held out from training, ECO achieves the best corrupted-input accuracy on four audio-visual benchmarks without sacrificing clean accuracy, and outperforms GRPO by a larger margin on the zero-shot benchmarks.

\end{abstract}

\begin{figure}[!t]
    \centering
    \includegraphics[width=1\linewidth]{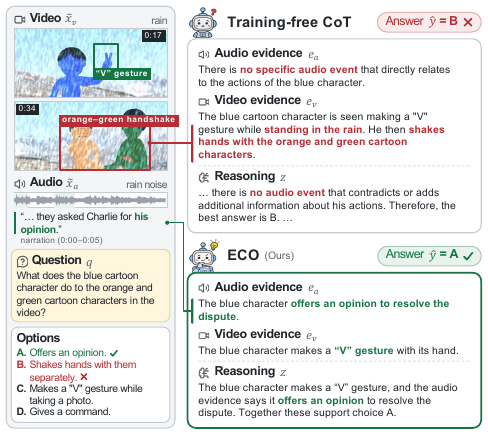}
    \caption{
    \textbf{Evidence selection under joint corruption.}
    On a rain-corrupted Daily-Omni example, training-free CoT overlooks the surviving narration and relies only on the visual evidence, yielding an incorrect answer. On the other hand, ECO jointly captures the audio-visual evidence and combines it to answer correctly.}
    \label{fig:teaser}
\end{figure}

\section{Introduction}
\label{sec:intro}

Audio-visual large language models (AVLLMs) integrate visual events, speech, and environmental sounds to understand scenes and answer questions about videos~\cite{qwen25omni}.
In real-world environments, however, adverse weather, environmental noise, and recording artifacts can corrupt both modalities~\cite{hendrycks2019benchmarking,maharana2025avrobustbench}, leaving neither as consistently reliable source of information or clean reference for the other.
The model must instead find the question-relevant information that remains observable in two corrupted streams.

Existing robustness research leaves this setting largely unaddressed.
Corruption benchmarks evaluate audio-visual recognition models~\cite{maharana2025avrobustbench} and vision-language models~\cite{usama2025analysing}, and robust training for video reasoning targets visual perturbations alone~\cite{he2026rova}.
For AVLLMs, prior work addresses semantic perturbations such as inconsistent or missing modalities~\cite{chowdhury2025avtrustbench} or resists acoustic interference by distilling from a teacher that hears clean audio~\cite{shui2026opcad}.
How to train an AVLLM to reason when audio and video are both corrupted at the signal level remains open.
We study this problem in audio-visual question answering, where corruption changes the observations but not the question or its answer, so the clean input can serve as a reference during training even though it is unavailable at inference.

A natural remedy is to have the model state what it perceives before answering~\cite{wei2022chainofthought}, yet such chain-of-thought (CoT) prompting lowers the corrupted-input accuracy of a base AVLLM on all four benchmarks we study (Tab.~\ref{tab:main_results}).
As in Fig.~\ref{fig:teaser}, the model overlooks or distorts cues that remain observable and then reasons coherently from these flawed premises to a wrong answer.
Robust reasoning under joint corruption is therefore first a problem of evidence.

Learning to state the evidence that survives corruption requires a supervision target and a learning signal, and existing recipes fall short on both.
CoT supervision~\cite{feng2025videor1,sun2025videosalmonno1,xu2025llavacot} relies on reference rationales, but those written from the clean input cite cues that the corrupted input no longer contains, whereas those written from the corrupted input inherit its perceptual errors.
GRPO~\cite{shao2024deepseekmath} needs no reference, but assigns one advantage to the whole response according to the final answer, so useful evidence is penalized whenever the subsequent reasoning fails.

To address these challenges, we propose Evidence-Centric Optimization (ECO), a two-stage framework that supplies both the supervision target and the learning signal.
For supervision, Corroborated CoT keeps only claims about the corrupted input that the paired clean input corroborates, removing clean-only premises and reducing corruption-induced errors.
Supervised fine-tuning (SFT) on these targets teaches the model to state what remains observable.

For the learning signal, evidence-centric reinforcement learning (RL) branches rollouts at the evidence-reasoning boundary and assigns evidence-anchored credit:
each evidence description is credited by the success rate of its continuations, and each continuation is compared only with those sharing its evidence.
Under joint corruption, evidence descriptions can differ in how well they capture the remaining informative cues, yet a limited sample of continuations may not reveal these differences through answer correctness alone.
We therefore introduce an auxiliary evidence-gain term that refines evidence credit using evidence-given answer probability, without requiring an external judge.

With all evaluation corruption types held out from training, ECO attains the best corrupted-input accuracy on four audio-visual QA benchmarks without losing clean accuracy, and its margin over GRPO is largest in the zero-shot evaluation setting.
On WorldSense, its accuracy at the highest corruption severity even exceeds that of the base model at the lowest.
Ablations show that Corroborated CoT is the only supervision that leads under corruption in every setting and that separating evidence and continuation credits, rather than branching rollouts alone, contributes the largest share of the gain over GRPO.
ECO also states better-supported evidence than GRPO while reasoning from it equally consistently, suggesting that the gain comes from the evidence.

Our main contributions are summarized as follows:
\begin{itemize}
    \item We show that AVLLMs under joint audio-visual corruption fail largely at the evidence stage, and they reason consistently from largely unsupported evidence.
    \item We propose ECO, combining Corroborated CoT supervision with evidence-centric RL that separately credits evidence prefixes and reasoning continuations, supplemented by an auxiliary evidence-gain term.
    \item On four benchmarks with held-out corruption types, ECO improves corrupted-input accuracy, most in zero-shot transfer, and ablations trace the gain to evidence-anchored credit assignment and better-supported evidence.
\end{itemize}

\begin{figure*}[t]
    \centering
    \includegraphics[width=\textwidth]{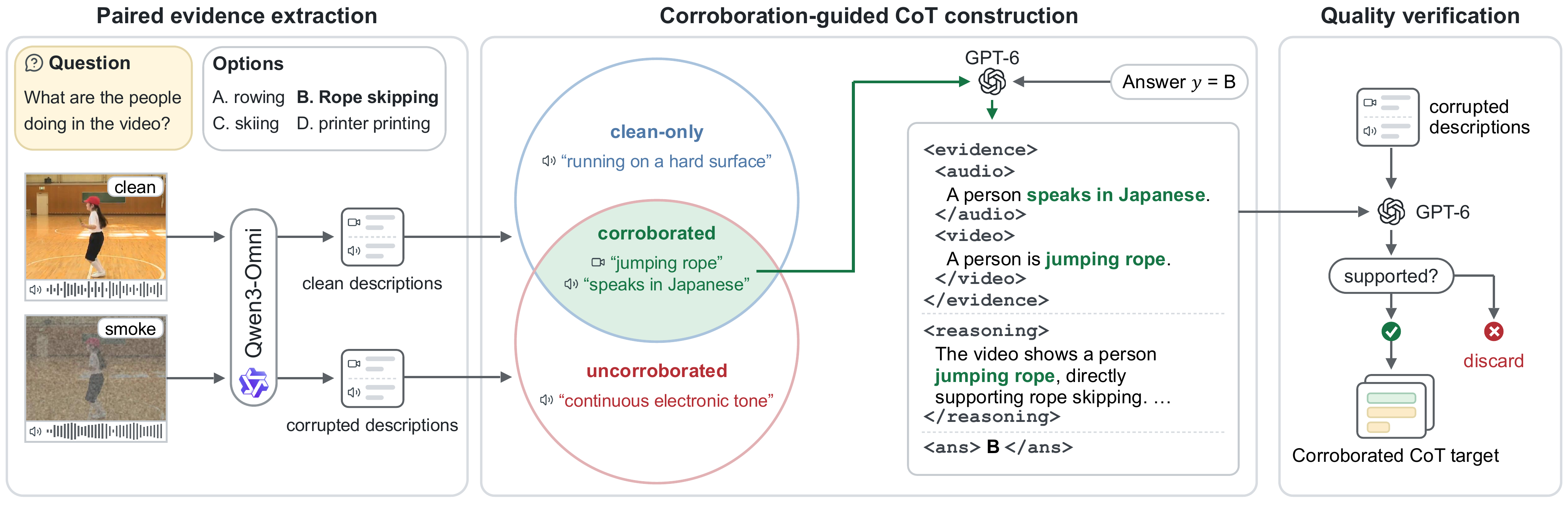}
    \caption{\textbf{Corroborated CoT construction pipeline.} A shared evidence extractor produces audio and visual descriptions from paired clean and corrupted inputs. We retain question-relevant claims from the corrupted descriptions only when corroborated by the clean descriptions, aiming to filter perceptual errors without introducing clean-only information. Given the correct answer, we generate reasoning grounded in these retained claims. A verifier then checks the evidence and reasoning against the corrupted descriptions. The resulting evidence--reasoning--answer targets are used for SFT on corrupted inputs.}
    \label{fig:reliable_cot}
\end{figure*}

\section{Related Work}
\label{sec:related}

\para{Audio-visual LLMs.}
AVLLMs have extended video understanding by incorporating sounds and speech alongside visual content and have grown into unified omni-modal architectures~\cite{tang2025video,ye2026omnivinci,ghosh2026audiovisualflamingoopenaudiovisual,sun2024video,damonlpsg2024videollama2,zhang-etal-2023-video,qwen25omni,qwen3omni}, while benchmarks increasingly require the joint use of both streams~\cite{hong2026worldsense,riahi2025valor32k,yang2022avqa,zhou2026dailyomni,li2025omnivideobench}.
However, these models are trained and evaluated almost entirely on clean inputs.
In this paper, we study how their reasoning can remain grounded in surviving evidence when both input streams are jointly corrupted.

\para{Robustness in multimodal models.}
Prior work examines multimodal robustness under missing and degraded inputs.
Multimodal models are sensitive to missing modalities, which fusion strategies can partly mitigate~\cite{ma2022missingmodality}, and vision-language and video reasoning models degrade under visual corruptions~\cite{usama2025analysing,he2026rova}.
For audio-visual inputs, benchmarks evaluate recognition models under co-occurring audio and visual corruptions~\cite{maharana2025avrobustbench}.
Remedies include test-time adaptation that reweights fusion toward the more reliable modality~\cite{yang2024read}, preference optimization that makes AVLLMs robust to adversarial and modality-dependency perturbations~\cite{chowdhury2025avtrustbench}, and distillation from clean audio against acoustic interference~\cite{shui2026opcad}.
These remedies rely on one modality remaining reliable, target perturbations other than signal-level degradation, or address a single corrupted modality.
We instead study reasoning when both streams are degraded at the signal level, asking which observations a model can still rely on and how to ground its reasoning in them.

\para{Multimodal Chain-of-Thought reasoning.}
CoT supervision and reinforcement learning have been extended to image, video, and audio-visual reasoning~\cite{dong2025insightv,feng2025videor1,guo2025mammothvl,yang2025r1onevision,sun2025mmverify,sun2025videosalmonno1,xu2025llavacot,zhang2024multimodalcot}.
Related studies distinguish perception from reasoning and supervise perception using external reasoners or judges, auxiliary perception sub-questions, or perception-specific objectives~\cite{gou2026rapid,jiang2026videop2r,wang2026papo,zhang2026pearl}, while others develop finer-grained learning signals through step-wise rewards or branched rollouts~\cite{guo2025spo,hou2025treerl,wang2026branching,zhang2025r1vl}.
However, these methods are developed for clean inputs, where the observations themselves can be trusted.
Under joint audio-visual corruption, the observations used as reasoning premises may themselves be incomplete or distorted.
Our work focuses on which evidence to learn under this condition and how to optimize its usefulness and use in subsequent reasoning.
ECO combines supervision from corrupted-input claims corroborated by clean-input observations with evidence-centric RL that credits this evidence by the policy’s own downstream outcomes, without an external judge, and separately credits the downstream utility of this evidence and the reasoning conditioned on it.

\section{Method}
\label{sec:method}
\subsection{Problem Formulation}
\label{sec:problem_formulation}

We consider audio-visual question answering under input corruption.
Let $\tilde{x}=(\tilde{x}_a,\tilde{x}_v)$ denote the corrupted audio and video, $q$ a question with candidate answers, and $y\in\mathcal{Y}$ the ground-truth answer label.
Given $u=(\tilde{x}_a,\tilde{x}_v,q)$, our goal is to answer using question-relevant information that remains observable after corruption.

To explicitly distinguish evidence generation from subsequent reasoning, we represent a response as the concatenation $o=(e,s)$.
The \emph{evidence prefix} $e=(e_a,e_v)$ states the model's audio and visual observations, while the \emph{reasoning continuation} $s=(z,\hat y)$ contains the subsequent reasoning and predicted answer.
The policy factorizes as
\begin{equation}
    \begin{aligned}
        \pi_\theta(o\mid u)
        &= \pi_\theta(e\mid u)\,\pi_\theta(s\mid u,e).
    \end{aligned}
\end{equation}
Both stages retain access to the corrupted audio and video.
We first construct Corroborated CoT targets (Sec.~\ref{sec:reliable_cot}) and use them to train the model to generate corroborated evidence and grounded reasoning through SFT (Sec.~\ref{sec:sft}), then refine the policy through evidence-centric RL with an auxiliary evidence-gain term (Sec.~\ref{sec:rl}).

\begin{figure*}[t]
    \centering
    \includegraphics[width=\textwidth]{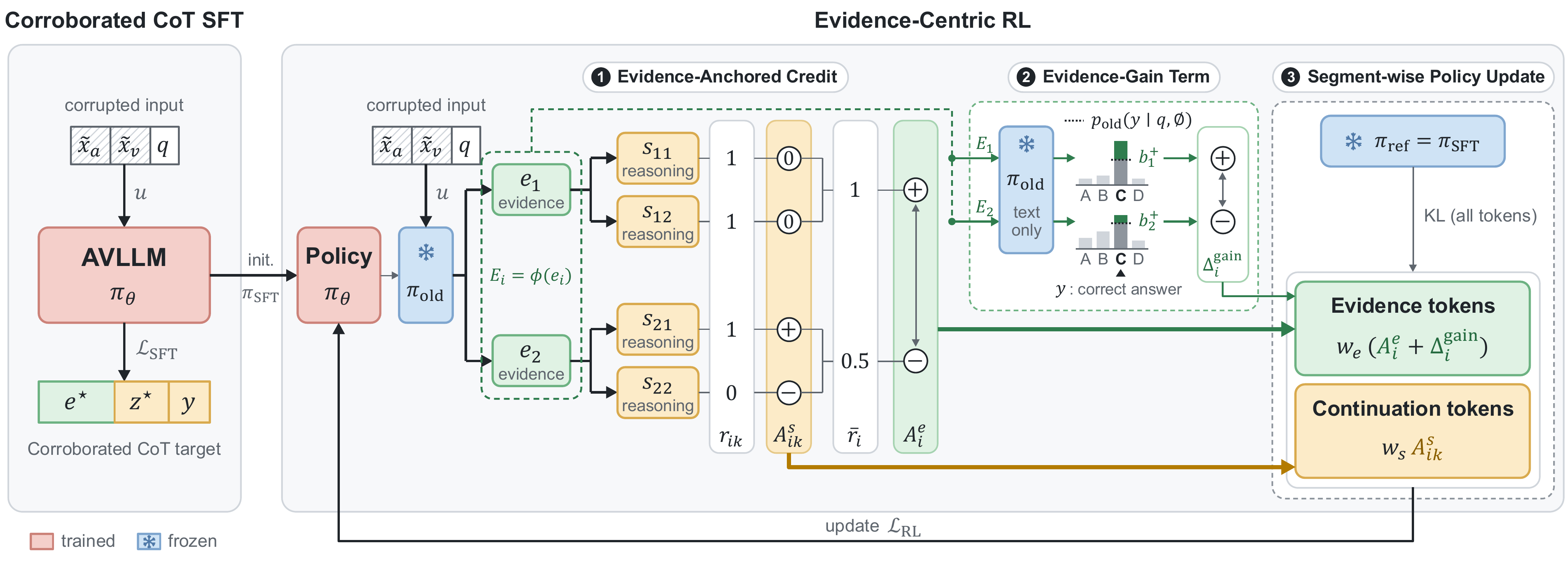}
    \caption{\textbf{The ECO training framework.} SFT initializes the policy using corrupted audio-visual inputs and corroborated CoT targets. Evidence-centric reinforcement learning branches the rollouts at the evidence--reasoning boundary, sampling multiple reasoning continuations for each evidence prefix while retaining access to the corrupted input. Evidence credit $A_i^e$ compares answer success rates across prefixes, whereas continuation credit $A_{ik}^s$ compares correctness among continuations sharing a prefix.
    The evidence-gain term provides an additional evidence-learning signal by comparing gains in correct-answer probability across prefixes. The policy update applies these evidence-anchored credits to each segment and adds the evidence-gain term only to evidence tokens.}
    \label{fig:training_eco_pp}
    \label{fig:training}
\end{figure*}

\subsection{Corroborated CoT Construction}
\label{sec:reliable_cot}

We construct Corroborated CoT training targets through three stages, following the \textit{evidence--reasoning--answer} structure defined in Sec.~\ref{sec:problem_formulation}, as illustrated in Fig.~\ref{fig:reliable_cot}.

\para{Paired Evidence Extraction.}
We collect approximately 20k question--answer pairs from AVQA~\cite{yang2022avqa} and {Valor32k-AVQA v2.0}~\cite{riahi2025valor32k} and construct clean--corrupted pairs using 10 of the 15 joint corruption types in AVRobustBench~\cite{maharana2025avrobustbench}, disjoint from the five used for evaluation (Sec.~\ref{sec:experimental_setup}), across 5 severity levels.
We use Qwen3-Omni-30B-A3B-Instruct~\cite{qwen3omni} to extract audio-visual evidence separately for each modality from both the clean and corrupted inputs. Using the same extractor for both keeps differences between the paired descriptions attributable to corruption.

\para{Corroboration-Guided CoT Construction.}
Training on clean-input descriptions can encourage the model to rely on details that are not observable under corruption, whereas descriptions generated from corrupted inputs can contain perceptual errors.
We therefore define corroborated evidence as question-relevant claims selected from the corrupted-input descriptions and corroborated by the clean-input descriptions.
This criterion aims to retain observations supported by the corrupted input while filtering out corruption-induced errors, providing supervision aligned with the information available to the model at inference time.

Specifically, we instruct GPT-6 Luna~\cite{openai2026luna} to retain claims satisfying this criterion and exclude clean-only information.
Given the ground-truth answer, the model then generates an explanation grounded only in the retained corroborated evidence.
The resulting CoT targets teach the model both to identify evidence that remains usable under corruption and to ground its subsequent reasoning in that evidence.
We delimit the three output sections using tags \texttt{\textless evidence\textgreater}, \texttt{\textless reasoning\textgreater}, and \texttt{\textless ans\textgreater} with their corresponding closing tags. Within the evidence section, \texttt{\textless audio\textgreater} and \texttt{\textless video\textgreater} tags distinguish the modalities.

\para{Quality Verification.}
We use GPT-6 Astra~\cite{openai2026astra} to check whether generated evidence and reasoning are supported by the corrupted-input evidence descriptions, without access to the clean-input evidence. Final training set contains approximately 10.6k examples after verification and filtering.

\subsection{SFT using Corroborated CoT Targets}
\label{sec:sft}

We fine-tune the model on corrupted inputs paired with the Corroborated CoT targets constructed in Sec.~\ref{sec:reliable_cot}.
Each target response $o^\star$ contains evidence, reasoning, and the ground-truth answer.
We minimize the mean token-level negative log-likelihood over these input--target pairs:
\begin{equation}
    \mathcal{L}_{\mathrm{SFT}}(\theta)
    =
    -\mathbb{E}
    \left[
        \frac{1}{T}
        \sum_{t=1}^{T}
        \log \pi_\theta(o_t^\star\mid u,o_{<t}^\star)
    \right],
    \label{eq:sft}
\end{equation}
where $T$ is the target response length, including the end-of-sequence token.
The loss jointly supervises evidence generation, reasoning, and answer prediction under corrupted inputs.
The resulting policy $\pi_{\mathrm{SFT}}$ serves as the initialization for RL.

\subsection{Evidence-Centric Reinforcement Learning}
\label{sec:rl}

Starting from $\pi_{\mathrm{SFT}}$, we refine evidence generation and reasoning through RL. Useful evidence can be followed by an incorrect answer, so assigning the same outcome credit to the entire response can penalize evidence for failures in subsequent reasoning.
Our evidence-centric RL separates these learning signals: evidence is credited by its downstream answer success rate, while each continuation is evaluated relative to others sharing the same evidence (Sec.~\ref{sec:outcome_credit}).

With few sampled continuations, success rates provide a coarse evidence signal and yield no relative evidence credit when all prefixes have the same success rate. The evidence-gain term complements this sparse signal with gains in correct-answer probability, retaining positive gains only for evidence with at least one correct continuation (Sec.~\ref{sec:probability_credit}).

\subsubsection{Evidence-Anchored Credit Assignment}
\label{sec:outcome_credit}

\para{Conditional rollouts.}
For each input $u$, we sample $G\geq2$ evidence prefixes and $K\geq2$ continuations per prefix from $\pi_{\mathrm{old}}$, the policy frozen at the start of the update:
\begin{equation}
    e_i\sim\pi_{\mathrm{old}}(\cdot\mid u),
    \qquad
    s_{ik}\sim\pi_{\mathrm{old}}(\cdot\mid u,e_i),
    \label{eq:conditional_rollouts}
\end{equation}
where $i\in\{1,\ldots,G\}$, $k\in\{1,\ldots,K\}$, and $s_{ik}=(z_{ik},\hat y_{ik})$.
This yields $GK$ responses $o_{ik}=(e_i,s_{ik})$.
We write the comparisons for general $G,K\ge 2$; the implementation and reported experiments use $G=K=2$.
Branching occurs at the evidence--reasoning boundary: each prefix is held fixed while its continuations reason with the same corrupted input.

\para{Outcome comparisons.}
The binary answer reward $r_{ik}$ measures final-answer correctness, and its mean $\bar{r}_i$ estimates the downstream success rate of prefix $e_i$:
\begin{equation}
    r_{ik}=\mathbf{1}[\hat{y}_{ik}=y],
    \quad
    \bar{r}_i=\frac{1}{K}\sum_{k=1}^{K}r_{ik}.
    \label{eq:outcome_reward}
\end{equation}
We define \emph{evidence credit} and \emph{continuation credit} through relative outcome comparisons at two levels:
\begin{equation}
    A^e_i=\frac{G}{G-1}\!\cdot\!\frac{\bar{r}_i-\bar{r}}{\sigma_r+\epsilon},
    \quad
    A^s_{ik}=\frac{K}{K-1}\!\cdot\!\frac{r_{ik}-\bar{r}_i}{\sigma_r+\epsilon},
    \label{eq:outcome_credit}
\end{equation}
where $\bar{r}$ and $\sigma_r$ denote the mean and sample standard deviation of all $GK$ rewards, and $\epsilon>0$ a numerical stability constant.
Evidence credit favors prefixes whose continuations succeed more often than those of other prefixes.
Continuation credit favors successful reasoning relative to alternatives sharing the same evidence.
These credits assign learning signals according to the relative downstream answer utility of evidence and continuations.

\subsubsection{Auxiliary Evidence-Gain Term}
\label{sec:probability_credit}

The evidence-gain term supplements outcome-based evidence credit using the frozen policy's answer probabilities.
Let $E_i=\phi(e_i)$ be the audio and visual observations that a fixed text-processing function $\phi$ extracts from $e_i$.
We probe $\pi_{\mathrm{old}}$ using text only, and denote its correct-answer probability normalized over candidate labels by $p_{\mathrm{old}}(y\mid q,E)$.
The probe receives the question and candidates, with or without these observations; the correct label is used only to score its output.
We compute the positive probability gain:
{\begin{equation}
    b_i=\max\!\left\{0,\,
    p_{\mathrm{old}}(y\mid q,E_i)
    -p_{\mathrm{old}}(y\mid q,\varnothing)\right\}.
    \label{eq:probability_utility}
\end{equation}}
Subtracting the question-only baseline measures additional answer support beyond the confidence from the question and choices alone.
The positive-part operation assigns zero utility when the evidence does not increase this probability.

Because the probe sees neither audio nor video, a high gain alone could reward text that is predictive only to the probe. We therefore
retain gains only for prefixes with at least one correct continuation, defining $b_i^+=\mathbf{1}[\bar{r}_i>0]b_i$. We then compare them across prefixes:
\begin{equation}
    \Delta_i^{\mathrm{EG}}=\lambda
    \left(b_i^+-\frac{1}{G-1}\sum_{j\ne i}b_j^+\right),
    \label{eq:probability_credit}
\end{equation}
where $\lambda\geq0$ controls the auxiliary signal.
The evidence-gain term distinguishes prefixes with equal success rates, but is zero when all sampled answers are incorrect.

\begin{table*}[t]
\centering
\caption{\textbf{Quantitative results on four audio-visual benchmarks.} Accuracy (\%) is reported for clean inputs and five joint corruption conditions at severity 5. Baseline is the base Qwen2.5-Omni-7B with direct answering, and parentheses show percentage-point changes from it (green: increase; red: decrease; gray: unchanged). Training-free CoT uses the base model with explicit CoT prompting and no parameter updates. Corrupt Avg. averages the five corruption conditions; Overall Avg. averages all six conditions. Bold indicates the best result in each column within each benchmark.}
\label{tab:main_results}
\small
\newcommand{\baselinechange}[2]{\,{\scriptsize\textcolor{#1}{(#2)}}}
\setlength{\tabcolsep}{2pt}
\begin{tabular*}{\textwidth}{@{\extracolsep{\fill}}lcccccccc@{}}
\toprule
 & \multicolumn{6}{c}{Corruption Type} & \multirow{2}{*}[-\dimexpr\aboverulesep/2+\cmidrulewidth/2+\belowrulesep/2\relax]{\shortstack{Corrupt\\Avg.}} & \multirow{2}{*}[-\dimexpr\aboverulesep/2+\cmidrulewidth/2+\belowrulesep/2\relax]{\shortstack{Overall\\Avg.}} \\
\cmidrule(lr){2-7}
Model & Clean & Gaussian & Impulse & Rain & Wind & Crowd & & \\
\midrule
\multicolumn{9}{l}{\textit{AVQA (test set)}} \\
Baseline & 88.80 & 75.60 & 73.60 & 80.70 & 76.90 & 80.50 & 77.46 & 79.35  \\
Training-free CoT & 87.20\baselinechange{red}{-1.60} & 72.00\baselinechange{red}{-3.60} & 70.20\baselinechange{red}{-3.40} & 76.30\baselinechange{red}{-4.40} & 73.80\baselinechange{red}{-3.10} & 77.70\baselinechange{red}{-2.80} & 74.00\baselinechange{red}{-3.46} & 76.20 \baselinechange{red}{-3.15} \\
SFT & 89.00\baselinechange{green!50!black}{+0.20} & 78.90\baselinechange{green!50!black}{+3.30} & 74.50\baselinechange{green!50!black}{+0.90} & 80.30\baselinechange{red}{-0.40} & 76.90\baselinechange{gray}{0.00} & 81.90\baselinechange{green!50!black}{+1.40} & 78.50\baselinechange{green!50!black}{+1.04} & 80.25 \baselinechange{green!50!black}{+0.90} \\
SFT + GRPO & 89.60\baselinechange{green!50!black}{+0.80} & \textbf{79.20}\baselinechange{green!50!black}{+3.60} & 75.40\baselinechange{green!50!black}{+1.80} & 81.90\baselinechange{green!50!black}{+1.20} & \textbf{78.10}\baselinechange{green!50!black}{+1.20} & 81.70\baselinechange{green!50!black}{+1.20} & 79.26\baselinechange{green!50!black}{+1.80} & 80.98 \baselinechange{green!50!black}{+1.63} \\
\textbf{ECO} & \textbf{90.10}\baselinechange{green!50!black}{+1.30} & \textbf{79.20}\baselinechange{green!50!black}{+3.60} & \textbf{76.00}\baselinechange{green!50!black}{+2.40} & \textbf{82.50}\baselinechange{green!50!black}{+1.80} & 78.00\baselinechange{green!50!black}{+1.10} & \textbf{82.30}\baselinechange{green!50!black}{+1.80} & \textbf{79.60}\baselinechange{green!50!black}{+2.14} & \textbf{81.35} \baselinechange{green!50!black}{+2.00} \\
\midrule
\multicolumn{9}{l}{\textit{Valor32k-AVQA v2.0 (test set)}} \\
Baseline & 75.40 & 66.00 & 66.10 & 65.80 & 68.60 & 71.90 & 67.68 & 68.97  \\
Training-free CoT & 72.60\baselinechange{red}{-2.80} & 62.70\baselinechange{red}{-3.30} & 63.50\baselinechange{red}{-2.60} & 62.40\baselinechange{red}{-3.40} & 65.10\baselinechange{red}{-3.50} & 68.40\baselinechange{red}{-3.50} & 64.42\baselinechange{red}{-3.26} & 65.78 \baselinechange{red}{-3.19} \\
SFT & 75.90\baselinechange{green!50!black}{+0.50} & 68.70\baselinechange{green!50!black}{+2.70} & 67.90\baselinechange{green!50!black}{+1.80} & 69.30\baselinechange{green!50!black}{+3.50} & 70.60\baselinechange{green!50!black}{+2.00} & 71.60\baselinechange{red}{-0.30} & 69.62\baselinechange{green!50!black}{+1.94} & 70.67 \baselinechange{green!50!black}{+1.70} \\
SFT + GRPO & \textbf{76.50}\baselinechange{green!50!black}{+1.10} & \textbf{68.90}\baselinechange{green!50!black}{+2.90} & \textbf{70.00}\baselinechange{green!50!black}{+3.90} & 70.40\baselinechange{green!50!black}{+4.60} & 71.40\baselinechange{green!50!black}{+2.80} & 73.60\baselinechange{green!50!black}{+1.70} & 70.86\baselinechange{green!50!black}{+3.18} & 71.80 \baselinechange{green!50!black}{+2.83} \\
\textbf{ECO} & \textbf{76.50}\baselinechange{green!50!black}{+1.10} & 68.70\baselinechange{green!50!black}{+2.70} & 69.50\baselinechange{green!50!black}{+3.40} & \textbf{70.80}\baselinechange{green!50!black}{+5.00} & \textbf{72.20}\baselinechange{green!50!black}{+3.60} & \textbf{74.70}\baselinechange{green!50!black}{+2.80} & \textbf{71.18}\baselinechange{green!50!black}{+3.50} & \textbf{72.07} \baselinechange{green!50!black}{+3.10} \\
\midrule
\multicolumn{9}{l}{\textit{WorldSense}} \\
Baseline & 48.44 & 43.43 & 42.80 & 43.94 & 43.06 & 43.30 & 43.31 & 44.16  \\
Training-free CoT         & 42.18\baselinechange{red}{-6.26} & 41.18\baselinechange{red}{-2.25} & 40.05\baselinechange{red}{-2.75} & 40.28\baselinechange{red}{-3.66} & 40.53\baselinechange{red}{-2.53} & 40.18\baselinechange{red}{-3.12} & 40.44\baselinechange{red}{-2.87} & 40.73 \baselinechange{red}{-3.43} \\
SFT & 47.93\baselinechange{red}{-0.51} & 44.56\baselinechange{green!50!black}{+1.13} & 44.56\baselinechange{green!50!black}{+1.76} & 45.33\baselinechange{green!50!black}{+1.39} & 43.06\baselinechange{gray}{0.00} & 46.81\baselinechange{green!50!black}{+3.51} & 44.86\baselinechange{green!50!black}{+1.55} & 45.37 \baselinechange{green!50!black}{+1.21} \\
SFT + GRPO & 49.19\baselinechange{green!50!black}{+0.75} & 45.06\baselinechange{green!50!black}{+1.63} & 43.30\baselinechange{green!50!black}{+0.50} & 44.95\baselinechange{green!50!black}{+1.01} & 42.55\baselinechange{red}{-0.51} & 45.93\baselinechange{green!50!black}{+2.63} & 44.36\baselinechange{green!50!black}{+1.05} & 45.16 \baselinechange{green!50!black}{+1.00} \\
\textbf{ECO} & \textbf{50.31}\baselinechange{green!50!black}{+1.87} & \textbf{46.31}\baselinechange{green!50!black}{+2.88} & \textbf{44.68}\baselinechange{green!50!black}{+1.88} & \textbf{47.47}\baselinechange{green!50!black}{+3.53} & \textbf{45.20}\baselinechange{green!50!black}{+2.14} & \textbf{48.56}\baselinechange{green!50!black}{+5.26} & \textbf{46.45}\baselinechange{green!50!black}{+3.14} & \textbf{47.09} \baselinechange{green!50!black}{+2.93} \\
\midrule
\multicolumn{9}{l}{\textit{Daily-Omni}} \\
Baseline & 63.24 & 57.56 & 56.64 & 57.67 & 57.67 & 58.90 & 57.69 & 58.61  \\
Training-free CoT        & 56.39\baselinechange{red}{-6.85} & 53.05\baselinechange{red}{-4.51} & 51.88\baselinechange{red}{-4.76} & 51.85\baselinechange{red}{-5.82} & 51.77\baselinechange{red}{-5.90} & 50.13\baselinechange{red}{-8.77} & 51.74\baselinechange{red}{-5.95} & 52.51 \baselinechange{red}{-6.10} \\
SFT & 62.32\baselinechange{red}{-0.92} & 57.06\baselinechange{red}{-0.50} & 56.73\baselinechange{green!50!black}{+0.09} & 55.56\baselinechange{red}{-2.11} & 58.52\baselinechange{green!50!black}{+0.85} & 56.73\baselinechange{red}{-2.17} & 56.92\baselinechange{red}{-0.77} & 57.82 \baselinechange{red}{-0.79} \\
SFT + GRPO & 64.75\baselinechange{green!50!black}{+1.51} & 58.48\baselinechange{green!50!black}{+0.92} & 56.73\baselinechange{green!50!black}{+0.09} & \textbf{58.01}\baselinechange{green!50!black}{+0.34} & 58.52\baselinechange{green!50!black}{+0.85} & 59.23\baselinechange{green!50!black}{+0.33} & 58.19\baselinechange{green!50!black}{+0.50} & 59.28 \baselinechange{green!50!black}{+0.67} \\
\textbf{ECO} & \textbf{65.00}\baselinechange{green!50!black}{+1.76} & \textbf{59.40}\baselinechange{green!50!black}{+1.84} & \textbf{59.31}\baselinechange{green!50!black}{+2.67} & \textbf{58.01}\baselinechange{green!50!black}{+0.34} & \textbf{60.03}\baselinechange{green!50!black}{+2.36} & \textbf{59.57}\baselinechange{green!50!black}{+0.67} & \textbf{59.26}\baselinechange{green!50!black}{+1.57} & \textbf{60.22} \baselinechange{green!50!black}{+1.61} \\
\bottomrule
\end{tabular*}
\end{table*}

\begin{figure*}[!t]
    \centering
    \includegraphics[width=\textwidth]{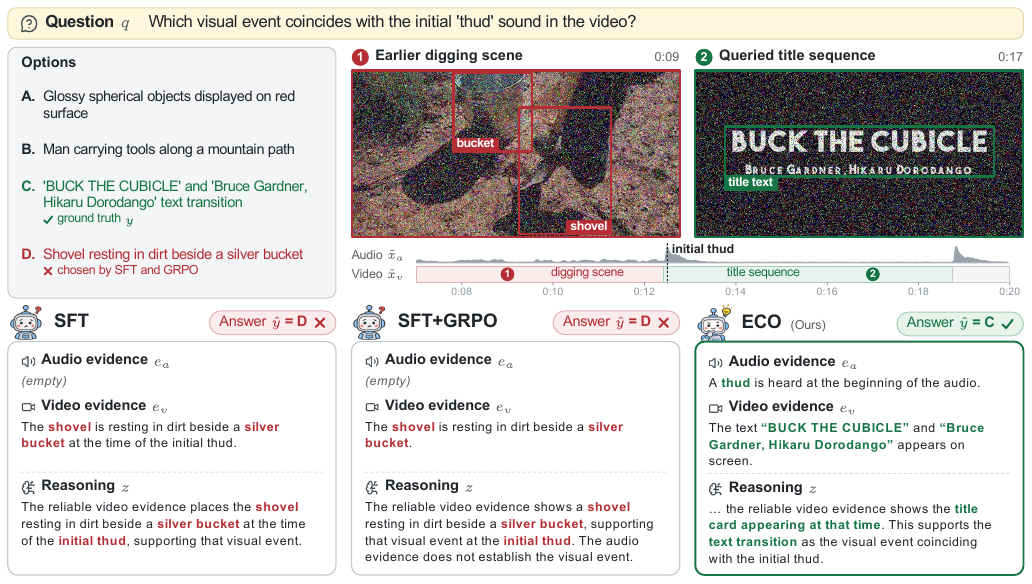}
    \caption{\textbf{Qualitative results on Daily-Omni.} On an impulse-corrupted Daily-Omni example, SFT and GRPO describe a shovel and silver bucket from an earlier scene and select the incorrect answer (D) for the initial thud. Both leave audio evidence empty. ECO identifies the title text, links it to the thud, and selects the correct answer (C). Frames illustrate scene correspondence, not exact sound onset.}
    \label{fig:qualitative_temporal}
\end{figure*}

\subsubsection{Segment-wise Policy Update}
\label{sec:update}

We apply each credit only to its corresponding response segment.
Let $L_i$ and $T_{ik}$ be the evidence-prefix and complete-response lengths, respectively.
The token advantage is computed as
\begin{equation}
    A_{ik,t}=\begin{cases}
        w_e\bigl(A_i^e+\Delta_i^{\mathrm{EG}}\bigr), & 1\leq t\leq L_i,\\
        w_s A_{ik}^s, & L_i<t\leq T_{ik}.
    \end{cases}
    \label{eq:probability_token_credit}
\end{equation}
where $w_e, w_s \geq 0$ weight the evidence and continuation advantages, respectively.
All continuations of a prefix share its evidence credit; the evidence-gain term leaves continuation credit unchanged.
We take one on-policy update per fresh rollout batch using
\begin{equation}
    \begin{aligned}
        \mathcal{L}_{\mathrm{RL}}(\theta)
        &\!=\!\mathbb{E}\left[
        \!\frac{1}{GK}\!\sum_{i=1}^{G}\!\sum_{k=1}^{K}\!\frac{1}{T_{ik}}\!
        \sum_{t=1}^{T_{ik}}\!\ell_{ik,t}(\theta)\!
        \right],\\
        \ell_{ik,t}(\theta)
        &\!=\!-\!A_{ik,t}\!\log\pi_\theta(o_{ik,t}\!\mid\! u,\!o_{ik,<t})
        \!+\!\beta\kappa_{ik,t}(\theta),
    \end{aligned}
    \label{eq:rl}
\end{equation}
where $\kappa_{ik,t}$ is the sampled KL regularizer used in GRPO~\cite{shao2024deepseekmath}, with frozen reference $\pi_{\mathrm{ref}}=\pi_{\mathrm{SFT}}$ and weight $\beta$.
The expectation is over training inputs and branched rollouts sampled from $\pi_{\mathrm{old}}$.
\khrho{Sampled tokens, advantages, and probe probabilities are held fixed during the update.}
At inference, the model generates a single response without branching or probes.

\section{Experiments}
\label{sec:experiments}

\subsection{Experimental Setup}
\label{sec:experimental_setup}
\para{Model and training.}
We use Qwen2.5-Omni-7B~\cite{qwen25omni} as the base AVLLM.
Corroborated CoT SFT uses 10,561 QA examples from AVQA and {Valor32k-AVQA v2.0}, excluding Daily-Omni source-video overlaps.
RL uses the same QA pool and training corruptions (Sec.~\ref{sec:reliable_cot}), starts from the SFT checkpoint with the same CoT targets, and is compared after 550 optimizer updates.
GRPO samples four independent responses per question, and our evidence-centric RL matches this budget with $G=2$ evidence prefixes and $K=2$ reasoning continuations per prefix, using $(w_e,w_s)=(1,1)$ and $\lambda=0.05$.

\para{Evaluation.}

We evaluate on fixed 1,000-question subsets of the AVQA~\cite{yang2022avqa} and Valor32k-AVQA v2.0~\cite{riahi2025valor32k}
 test splits, a fixed 799-question subset of WorldSense~\cite{hong2026worldsense}, and all 1,197 Daily-Omni~\cite{zhou2026dailyomni}
 questions, under clean inputs and five joint corruption conditions used in AVRobustBench at severity 5: Gaussian, Impulse, Rain, Wind, and Crowd.
 The evaluation corruption types are entirely disjoint from those used during SFT and RL.
We evaluate zero-shot transfer on WorldSense and Daily-Omni without additional training on either dataset.
We report accuracy per condition and unweighted averages over the five corrupted conditions (Corrupt Avg.) and all six conditions (Overall Avg.).

\subsection{Main Results}

\subsubsection{Quantitative Results.}

Table~\ref{tab:main_results} compares ECO with the baselines across the four evaluation benchmarks. ECO achieves the highest Corrupt Avg. and Overall Avg. on all four datasets, while matching or exceeding the best clean accuracy among the compared methods. Compared with SFT+GRPO, Corrupt Avg. increases by 0.34, 0.32, 2.09, and 1.07 percentage points, respectively. These results demonstrate improved robustness to unseen corruption types, including zero-shot transfer, while maintaining clean accuracy.

The intermediate baselines show that CoT prompting and response-level RL do not consistently improve robustness. Training-free CoT reduces clean and corrupted accuracy on every dataset, while SFT falls below the base model on Daily-Omni. On WorldSense, GRPO lowers Corrupt Avg. from 44.86\% after SFT to 44.36\%, whereas ECO reaches 46.45\%. The contrast supports training evidence generation and its use in reasoning, rather than relying on CoT prompting or standard answer-reward training alone.

\subsubsection{Qualitative Results.}

{Figure~\ref{fig:qualitative_temporal} illustrates how evidence selection affects subsequent reasoning on an impulse-corrupted Daily-Omni example. SFT and GRPO leave audio evidence empty and associate an earlier shovel-and-bucket scene with the queried thud; their reasoning then uses this temporal association to select the wrong answer. ECO identifies the surviving title text, links it to the thud, and selects the correct answer. This case illustrates the importance of selecting evidence relevant to the queried audio-visual event: an observation from the wrong scene can become a misleading premise for the subsequent conclusion.}

\subsection{Ablation Studies}

In this section, we examine CoT target construction, the contributions of evidence-centric RL and the auxiliary evidence-gain term, robustness across corruption severity, the allocation and coverage of learning signals, and evidence support and reasoning consistency.

\subsubsection{CoT Target Construction}

We compare clean, corrupted, and Corroborated CoT supervision with the corrupted training inputs and QA pairs fixed, both after SFT and after the same evidence-centric RL stage with the auxiliary evidence-gain term (\cref{tab:cot_ablation}). Corroborated CoT yields the highest Corrupt Avg. on both datasets at both stages, although clean CoT achieves higher clean accuracy after SFT. After RL, Corroborated CoT also achieves the highest clean accuracy. These results support selecting supervision that remains observable under corruption and is corroborated by clean inputs.

\begin{table}[htb]
\centering
\caption{\textbf{Ablation on CoT targets.} All training conditions use the same corrupted audio-visual inputs, QA pairs, output format, and training budget. Only the supervision changes.}
\label{tab:cot_ablation}
\small
\setlength{\tabcolsep}{2pt}
\begin{tabular*}{\linewidth}{@{\extracolsep{\fill}}lcccc@{}}
\toprule
 & \multicolumn{2}{c}{WorldSense} & \multicolumn{2}{c}{Daily-Omni} \\
\cmidrule(lr){2-3}\cmidrule(lr){4-5}
\multicolumn{1}{@{}c}{\multirow{2}{*}{Training CoT}} & \multirow{2}{*}{Clean} & Corrupt & \multirow{2}{*}{Clean} & Corrupt \\
 & & Avg. & & Avg. \\
\midrule
\multicolumn{5}{l}{\textit{SFT}} \\
Clean CoT & \textbf{48.56} & 44.79 & \textbf{63.07} & 55.96 \\
Corrupted CoT & 47.06 & 43.73 & 61.24 & 56.38 \\
\textbf{Corroborated CoT} & 47.93 & \textbf{44.86} & 62.32 & \textbf{56.92} \\
\midrule
\multicolumn{5}{l}{\textit{SFT + RL}} \\
Clean CoT & 48.81 & 46.14 & 64.41 & 59.15 \\
Corrupted CoT & 49.69 & 45.82 & 64.33 & 58.28 \\
\textbf{Corroborated CoT} & \textbf{50.31} & \textbf{46.45} & \textbf{65.00} & \textbf{59.26} \\
\bottomrule
\end{tabular*}
\end{table}

\subsubsection{Training Components}
Table~\ref{tab:component_ablation} compares branched sampling, evidence-centric RL, and the auxiliary evidence-gain term. With global credit, switching from four independent responses to branched rollouts increases Corrupt Avg. by 0.65\% on WorldSense and 0.12\% on Daily-Omni, but lowers clean accuracy on both. This mixed pattern may reflect changes in evidence diversity and group-level credit statistics when continuations share a prefix. However, with the same branching structure, evidence-centric RL without the evidence-gain term improves both clean and corrupted accuracy on both datasets. The clean-accuracy drop is therefore not inherent to branching, and the joint improvement supports assigning distinct credits to evidence prefixes and their continuations.

Adding the evidence-gain term further increases Corrupt Avg. to 46.45\% on WorldSense and 59.26\% on Daily-Omni, alongside higher clean accuracy on both datasets. These results support the evidence-gain term as a complementary signal within ECO.

\begin{table}[htb]
\centering
\caption{\textbf{Ablation on training components.} Branched rollouts use $G=K=2$. EAC denotes evidence-anchored credit, and EG denotes the evidence-gain term. $\checkmark$ and $\times$ indicate whether each component is enabled or disabled.}
\label{tab:component_ablation}
\small
\setlength{\tabcolsep}{2pt}
\begin{tabular*}{\linewidth}{@{\extracolsep{\fill}}ccccccc@{}}
\toprule
 & & & \multicolumn{2}{c}{WorldSense} & \multicolumn{2}{c}{Daily-Omni} \\
\cmidrule(lr){4-5}\cmidrule(lr){6-7}
\multirow{2}{*}{\shortstack{Branched\\rollouts}} & \multirow{2}{*}{EAC} & \multirow{2}{*}{EG} & \multirow{2}{*}{Clean} & Corrupt & \multirow{2}{*}{Clean} & Corrupt \\
 & & & & Avg. & & Avg. \\
\midrule
$\times$ & $\times$ & $\times$ & 49.19 & 44.36 & 64.75 & 58.19 \\
{$\checkmark$} & {$\times$} & {$\times$} & {48.56} & {45.01} & {63.58} & {58.31} \\
$\checkmark$ & $\checkmark$ & $\times$ & 49.81 & 46.02 & 64.83 & 58.90 \\
$\checkmark$ & $\checkmark$ & $\checkmark$ & \textbf{50.31} & \textbf{46.45} & \textbf{65.00} & {\textbf{59.26}} \\
\bottomrule
\end{tabular*}
\end{table}

\begin{figure}[htb]
    \centering
    \includegraphics[width=0.85\columnwidth]{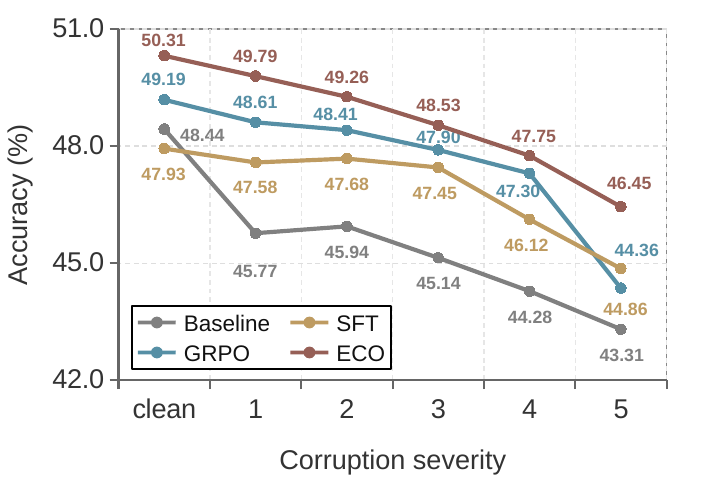}
    \caption{\textbf{Accuracy across corruption severities.} We report the unweighted average accuracy over five joint corruption conditions for each severity on WorldSense.}
    \label{fig:severity_credit_weights}
\end{figure}

\subsubsection{Robustness against Corruption Severity}

Figure~\ref{fig:severity_credit_weights} compares WorldSense accuracy across corruption severities, averaging accuracy over the five joint corruption conditions at each severity level from 1 to 5. Accuracy generally decreases as corruption becomes stronger, but ECO consistently outperforms all baselines from clean inputs through the highest severity. Notably, GRPO outperforms SFT at lower and intermediate severities but falls below it under the strongest corruption, whereas ECO maintains its advantage over both throughout. These results suggest that standard answer-reward training alone does not ensure robustness across corruption strengths, and support the effectiveness of ECO beyond a single severity setting.

\begin{figure}[htb]
\centering
\includegraphics[width=\linewidth]{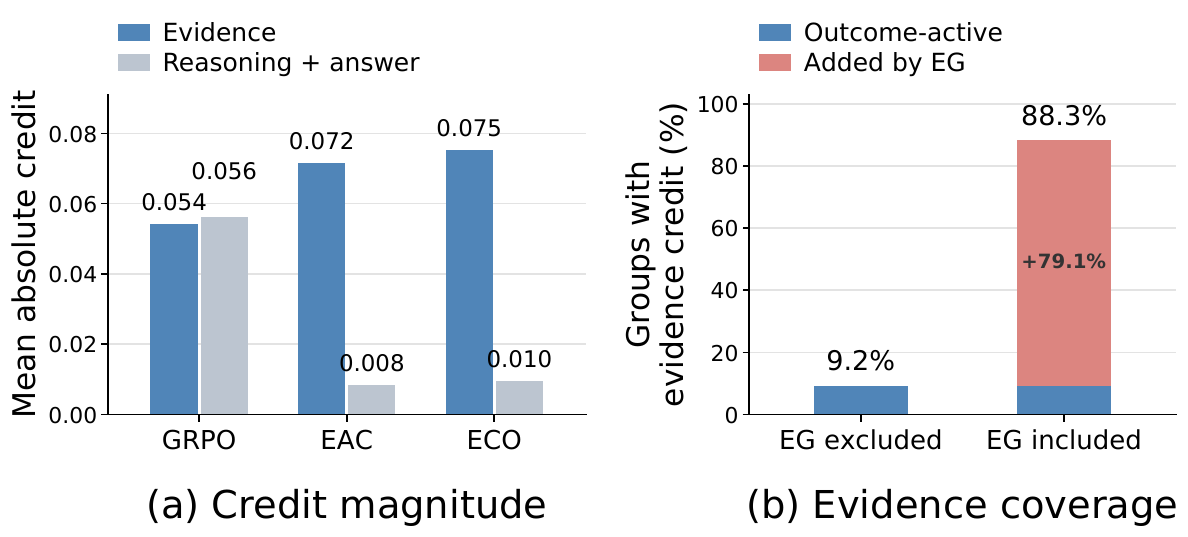}
\caption{\textbf{Learning signals.}
(a) Mean absolute credit allocated to evidence and reasoning/answer tokens, weighted by their token fractions. EAC denotes evidence-anchored credit assignment without the evidence-gain term.
(b) Percentage of QA groups with nonzero evidence credit, computed with and without the evidence-gain term on the same ECO rollouts.}
\label{fig:credit-magnitude-coverage}
\end{figure}

\subsubsection{Learning Signals}

\label{sec:learning_signals}

Figure~\ref{fig:credit-magnitude-coverage}(a) compares mean absolute credit weighted by each segment's token fraction. GRPO allocates similar credit magnitudes to evidence and reasoning/answer, whereas evidence-centric RL without the evidence-gain term allocates a larger share to evidence.

The evidence-gain term complements this allocation by broadening evidence-credit coverage: on the same ECO rollouts, including the evidence-gain term changes nonzero evidence credit from a signal available to only a small minority of groups to one available to most groups (Figure~\ref{fig:credit-magnitude-coverage}(b)). Together, these observations illustrate complementary roles: evidence-centric RL changes how outcome credit is allocated, while the evidence-gain term supplies additional evidence preferences when sampled outcomes provide no distinction.

\begin{figure}[htb]
\centering
\includegraphics[width=\columnwidth]{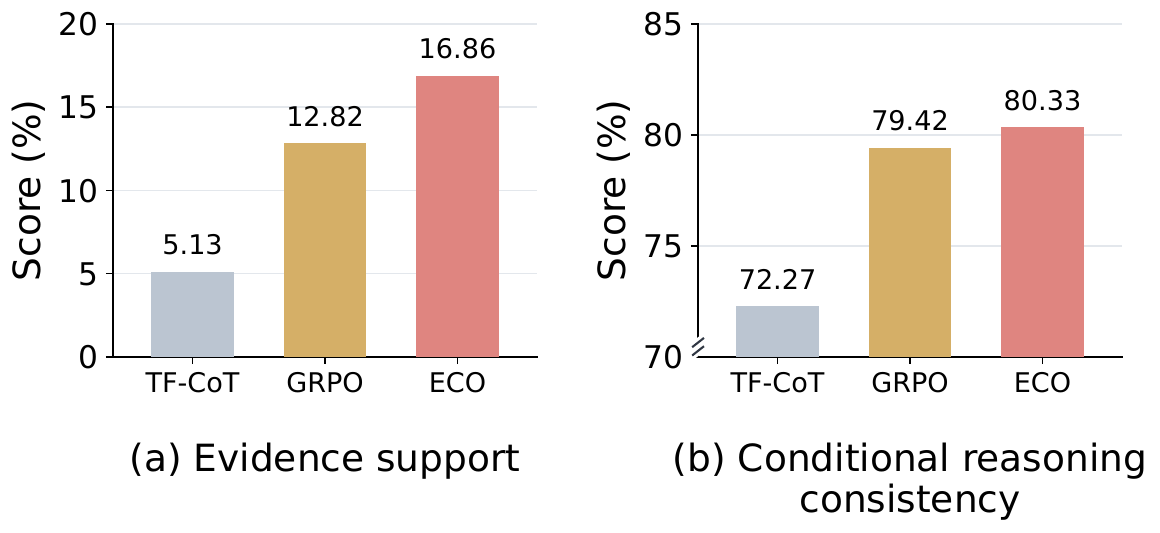}
\caption{\textbf{Evidence support and reasoning consistency.}
(a) NLI-based support for generated evidence from retained reference evidence. (b) LLM-judged support for reasoning statements given the model's own observations. All methods are evaluated on the same 117 WorldSense QA pairs from 81 clips.}
\label{fig:worldsense_evidence_quality}
\end{figure}

\subsubsection{{Evidence and Reasoning Quality}}

\label{sec:evidence_reasoning_quality}

Figure~\ref{fig:worldsense_evidence_quality} evaluates evidence support and conditional reasoning consistency on a shared WorldSense subset. References are constructed using the corroborated CoT construction pipeline in Sec.~\ref{sec:reliable_cot} and used only for this analysis. We use a DeBERTa-v3-large natural language inference (NLI) model~\cite{he2023debertav3} to measure support for generated observations from these references, and GPT-6-Luna~\cite{openai2026luna} as an LLM judge~\cite{zheng2023judging} to assess reasoning consistency with the model's own observations. ECO achieves higher evidence support than both training-free CoT and GRPO. Conditional reasoning consistency also exceeds training-free CoT but remains close to GRPO. This pattern is consistent with our emphasis on improving the evidence that serves as reasoning premises, while maintaining consistency in reasoning from those premises.

\section{Conclusion}
\label{sec:conclusion}

We presented ECO, a two-stage training framework for robust AVLLM reasoning under joint audio-visual corruption.
ECO combines Corroborated CoT supervision with evidence-centric RL that separately credits evidence and its reasoning continuations, complemented by an auxiliary evidence-gain term.
Experiments across four benchmarks show improved robustness to unseen corruption types, including zero-shot transfer, while maintaining clean-input performance.
Our analyses further reveal a shift in credit allocation toward evidence, broader evidence-credit coverage, and higher support for generated observations.
These findings support improving both the evidence used as reasoning premises and the learning signals assigned to it as a route to more robust AVLLM reasoning.

\clearpage
{
\small
\bibliographystyle{ieeenat_fullname}
\bibliography{shorstrings,main}
}

\end{document}